\pdfoutput=1
\documentclass[11pt,a4paper]{article}
\usepackage{jheppub_mod}
\usepackage{mathrsfs}
\usepackage{amsmath,amssymb}
\usepackage{siunitx}
\usepackage[colorlinks=true
  ,urlcolor=blue
  ,anchorcolor=blue
  ,citecolor=blue
  ,filecolor=blue
  ,linkcolor=blue
  ,menucolor=blue
  ,linktocpage=true
]{hyperref}
\usepackage[capitalize]{cleveref}
\usepackage{subfigure}
\usepackage{pdflscape}

\graphicspath{{./figures}}

\begin{document}

\makeatletter\renewcommand\preprint[1]{\gdef\@preprint{\hspace*{\fill}#1}}\makeatother
\preprint{RIKEN-iTHEMS-Report-26}
\title{Who Ordered Multiple Axions?}

\author[a]{Dan Kondo,}
\author[b,c,d,1]{Hitoshi Murayama,}\note{Hamamatsu Professor}
\author[b]{Risshin Okabe,}
\author[b]{Shota Saito,}
\author[e]{Yu Watanabe,}
\author[f,b,g,h,i]{and Masahito Yamazaki}

\affiliation[a]{Physics Department, Technion -- Israel Institute of Technology, Haifa 3200003, Israel}
\affiliation[b]{Kavli IPMU (WPI), UTIAS, The University of Tokyo, Kashiwa, Chiba 277-8583, Japan}
\affiliation[c]{Leinweber Institute for Theoretical Physics, University of California, Berkeley, CA 94720, USA}
\affiliation[d]{Ernest Orlando Lawrence Berkeley National Laboratory, Berkeley, CA 94720, USA}
\affiliation[e]{Department of Physics and Astronomy, University of California, Los Angeles, CA 90095-1547, USA}
\affiliation[f]{Department of Physics, University of Tokyo, Tokyo 113-0033, Japan}
\affiliation[g]{Center for Data-Driven Discovery (CD3), Kavli IPMU, UTIAS, University of Tokyo, Kashiwa, Chiba 277-8583, Japan}
\affiliation[h]{Trans-Scale Quantum Science Institute, University of Tokyo, Tokyo 113-0033, Japan}
\affiliation[i]{Center for Interdisciplinary Theoretical and Mathematical Sciences (iTHEMS), RIKEN, Saitama 351-0198, Japan}

\emailAdd{dan.kondo@campus.technion.ac.il}
\emailAdd{hitoshi.murayama@ipmu.jp}
\emailAdd{risshin.okabe@ipmu.jp}
\emailAdd{shota.saito@ipmu.jp}
\emailAdd{ywatanabe@physics.ucla.edu}
\emailAdd{yamazaki@hep-th.phys.s.u-tokyo.ac.jp}

\abstract{
When the Standard Model coupled to gravity is compactified on a circle, the radion potential can develop lower-dimensional vacua whose existence depends on the neutrino sector. Under the assumption that perturbatively stable non-supersymmetric anti-de Sitter (AdS) minima of the effective theory are inconsistent with quantum gravity, even if they are metastable, it has been argued that neutrinos should be Dirac. We show that, at the neutrino scale, this conclusion can be reversed by three to seven light bosonic degrees of freedom, such as the axions expected from string theory, unless $U(1)_{B-L}$ is an unbroken gauge symmetry. Two or more such light degrees of freedom are known to remove the AdS vacua at the neutrino scale for Majorana neutrinos. For Dirac neutrinos, on the other hand, AdS vacua exist for all neutrino masses with three to seven of them, even with periodic boundary conditions, and at least eight are needed to remove them once general $U(1)_{B-L}$ twisted boundary conditions are allowed. We also discuss an unbroken gauged $U(1)_{B-L}$, the heavier thresholds, cosmological hints of such axions, and neutrinoless double beta decay.
}

\maketitle

\section{Introduction}
    \label{sec:introduction}

One of the curious numerical coincidences of our Universe is that the energy scale of the cosmological constant (or dark energy), $\Lambda_{\rm c.c.}^{1/4}\sim O(\textrm{meV})$, is comparable to the scale of the neutrino masses $m_\nu$ inferred from oscillation experiments. At the same time, basic properties of the neutrinos are still unknown. Whether neutrinos are Dirac or Majorana particles remains an open question, although Majorana neutrinos are well motivated by the elegant type-I seesaw mechanism \cite{Minkowski:1977sc,Yanagida:1979as,Gell-Mann:1979vob,Mohapatra:1979ia}, and it is not known whether their masses follow the normal ordering (NO) or the inverted ordering (IO).

It is natural to ask whether a common principle relates the cosmological constant to the neutrino sector. String theory, as a candidate theory of quantum gravity, offers one such framework. General low-energy predictions of string theory are hard to extract, but the swampland program \cite{Vafa:2005ui,Ooguri:2006in} (see \cite{Brennan:2017rbf,Palti:2019pca} for reviews) aims to identify constraints that any effective field theory (EFT) consistent with quantum gravity must satisfy. A useful arena for such constraints is the ``landscape'' of the Standard Model (SM) \cite{Arkani-Hamed:2007ryu}: when the SM coupled to gravity is compactified on a circle $S^1$ of radius $R$, the cosmological constant and the Casimir energies of the light particles generate a potential for $R$, which may have lower-dimensional vacua. Since the relevant scale is $1/R\sim 10$--$100\,\textrm{meV}$, both the cosmological constant and the neutrino masses matter, and the coincidence $\Lambda_{\rm c.c.}^{1/4}\sim m_\nu$ is what makes the structure of these vacua non-trivial.

Ooguri and Vafa \cite{Ooguri:2016pdq} conjectured that non-supersymmetric AdS vacua supported by fluxes cannot be stable in a consistent theory of quantum gravity (see also \cite{Freivogel:2016qwc,Ooguri:2017njy}). Constraints on the neutrino sector follow if one assumes a stronger form of the conjecture, namely that any perturbatively stable non-supersymmetric AdS minimum of the effective theory is inconsistent, even without fluxes and even if it is only metastable in the full theory. The AdS$_3$ minima of the SM on $S^1$ are expected to be of the latter type \cite{Hamada:2017yji,Mirbabayi:2025kiv}. Such constraints have been derived in \cite{Ibanez:2017kvh,Hamada:2017yji,Gonzalo:2018tpb,Gonzalo:2018dxi}. In particular, for Majorana neutrinos an AdS$_3$ vacuum always exists, while for Dirac neutrinos the AdS vacuum is avoided if the lightest neutrino is sufficiently light. It has therefore been argued that the SM with Majorana neutrinos and no further light fields is ruled out \cite{Ooguri:2016pdq} and that the neutrinos should be Dirac, with an upper bound on the lightest neutrino mass \cite{Ibanez:2017kvh,Gonzalo:2018tpb} (see also \cite{Gonzalo:2021zsp} for a related argument based on the AdS distance conjecture \cite{Lust:2019zwm} and the dS conjecture applied to AdS vacua).

This conclusion depends on the boundary conditions and on the light particle content. In this paper we show that it can be reversed once two further ingredients are included; our main result, however, requires only the second.

The first ingredient is a twisted boundary condition. Harada and Nakayama \cite{Harada:2022ijm} pointed out that, since Dirac neutrinos are charged under the anomaly-free $U(1)_{B-L}$ symmetry of the SM, the boundary condition on $S^1$ can be twisted by a $U(1)_{B-L}$ rotation $e^{i\theta}$, which modifies the neutrino Casimir energy. They showed that for a range of $\theta$ an AdS$_3$ vacuum exists \emph{for any value} of the lightest neutrino mass, so that the argument of \cite{Ibanez:2017kvh} in favor of Dirac neutrinos is incomplete. They concluded that $U(1)_{B-L}$ must be broken to a discrete subgroup, for which the dangerous twists are absent and Dirac neutrinos remain viable; in their analysis these are $\mathbb{Z}_4$, $\mathbb{Z}_8$ or $\mathbb{Z}_{10}$ for NO and $\mathbb{Z}_4$ for IO \cite{Harada:2022ijm}. A Majorana neutrino, by contrast, admits only periodic or anti-periodic boundary conditions, $\theta=0,\pi$, corresponding to the choice of spin structure.

The second ingredient is axions. String compactifications typically contain many axions, often dozens or hundreds \cite{Witten:1984dg,Svrcek:2006yi,Arvanitaki:2009fg}. Axions much lighter than the neutrino scale contribute to the Casimir energy as massless bosons. Ibáñez et al.~\cite{Ibanez:2017kvh} already noted that two or more of them remove the AdS$_3$ vacua at the neutrino scale for Majorana neutrinos and that more than eight are needed for Dirac neutrinos (we find that eight suffice, since for $N_a=8$ the mass corrections make $V(R)$ negative at small $R$). They also found that for IO a single light axion produces an AdS$_3$ vacuum even for a massless lightest neutrino, gave the corresponding counting at the electron and muon thresholds, and remarked that multiple axions, as in the axiverse, avoid these AdS$_3$ vacua for both Majorana and Dirac neutrinos. Harada and Nakayama, who did not include axions, noted that additional light degrees of freedom would change their conclusion \cite{Harada:2022ijm}. Our main point is that, in this setup, the same axions distinguish Majorana from Dirac neutrinos. For Dirac neutrinos they make AdS$_3$ vacua \emph{easier} to form, and with three to seven of them an AdS$_3$ vacuum exists for any neutrino masses already with periodic boundary conditions, for NO as well as for IO. This result does not use the twist; the twist is needed only to exclude Dirac neutrinos with fewer than three light axions and to show that eight or more are required. Periodic boundary conditions are available both for an approximate global $U(1)_{B-L}$ and for a discrete gauge subgroup. An unbroken gauged $U(1)_{B-L}$ is different: the twist becomes a dynamical Wilson line, which is driven towards $\theta=\pi$, and on this branch we find no three-dimensional vacuum within the regime of validity of the EFT (\cref{sec:gaugedBL}). We also give the critical twist for general $N_a$ and examine the electron, muon and pion thresholds, where we find that the radion minima are unstable along, or not stationary in, the electromagnetic Wilson line.

Present-day cosmology offers several hints of ultralight axions: some of the tensions with the $\Lambda$CDM model \cite{Abdalla:2022yfr}, such as the $H_0$ and $S_8$ tensions, as well as the reported cosmic birefringence of the CMB \cite{Minami:2020odp,Eskilt:2022cff}, could be explained by ultralight axions of different masses, and dark matter may itself be an axion (\cref{sec:candidates}). If taken at face value, these observations may point to 
at least two axions lighter than roughly the heaviest neutrino mass, $m_a\lesssim\SI{50}{meV}$, as required for Majorana neutrinos in our analysis.

Combining the two ingredients, we find (\cref{tab:summary}) that with three to seven axions much lighter than the meV scale, Dirac neutrinos are excluded and only Majorana neutrinos avoid the AdS$_3$ vacua at the neutrino scale, unless $U(1)_{B-L}$ is an unbroken gauge symmetry; with eight or more, both do. This reverses the conclusion of \cite{Ooguri:2016pdq,Ibanez:2017kvh,Gonzalo:2018tpb}. Paraphrasing Isidor I.\ Rabi's remark on the muon, one may ask: ``who ordered multiple axions?'' Our answer is the Majorana neutrinos, which require additional light degrees of freedom, most naturally axions (\cref{sec:axions}). These statements refer to the light spectrum we consider (the SM, gravity and light axions), rely on the strengthened AdS conjecture of \cref{sec:AdS}, and concern the AdS$_3$ vacua at the neutrino scale: radion minima at shorter distances are not used, and the full potential including the electromagnetic Wilson line at those scales is not fully analyzed (\cref{sec:thresholds}). A generic axiverse with a large number of axions may well contain eight or more axions below the meV scale, in which case the AdS conjecture does not distinguish between Majorana and Dirac neutrinos.

\begin{table}[tbp]
    \centering
    \begin{tabular}{c|c|c}
         & without axions & with $N_a$ light axions \\ \hline
       Majorana & $\times$ & $\checkmark$ ($N_a\ge 2$) \\ \hline
       Dirac, suitable $\mathbb{Z}_N$ & $\triangle$ (light $m_\nu$ only) & $\times$ ($1\le N_a\le 7$)$^*$, \ $\checkmark$ ($N_a\ge8$) \\
       Dirac, approx.\ global $U(1)_{B-L}$ & $\times$ & $\times$ ($N_a\le 7$), \ $\checkmark$ ($N_a\ge 8$) \\
    \end{tabular}
    \caption{Summary of our results: compatibility of the SM coupled to gravity with the strengthened AdS conjecture of \cref{sec:AdS} at the neutrino scale, for the compactification on $S^1$. $N_a$ counts axions much lighter than the meV scale (see \cref{sec:thresholds} for the heavier thresholds).
    ``$\checkmark$'' and ``$\times$'' indicate compatibility and incompatibility, respectively, and ``$\triangle$'' indicates compatibility only for sufficiently light neutrinos (lightest mass $\lesssim\SI{7.63}{meV}$ for NO and $\lesssim\SI{2.53}{meV}$ for IO from the periodic compactification, updating \cite{Ibanez:2017kvh}; for NO the other holonomies of $\mathbb{Z}_8$ and $\mathbb{Z}_{10}$ strengthen these bounds, while for IO they lead to AdS$_3$ vacua for any mass, see \cref{sec:twisted_results}).
    The Majorana mass term breaks $U(1)_{B-L}$ to $\mathbb{Z}_2$, so the Majorana row does not depend on how $U(1)_{B-L}$ is realized. The Dirac rows correspond to cases (ii) and (i) of \cref{sec:twist}; for an unbroken gauged $U(1)_{B-L}$ (case (iii)), see \cref{sec:gaugedBL}.
    $^*$Except for NO with $N_a=1,2$ and sufficiently light neutrinos (see \cref{sec:with_axions}).}
    \label{tab:summary}
\end{table}

The rest of this paper is organized as follows.
In \cref{sec:landscape} we review the radion potential for the SM compactified on $S^1$, including twisted boundary conditions and light axions.
In \cref{sec:AdS} we apply the non-supersymmetric AdS conjecture and derive the results summarized in \cref{tab:summary}.
In \cref{sec:axions} we discuss why several ultralight axions are natural from the viewpoint of string theory and cosmology.
We conclude and discuss the caveats and implications of our analysis in \cref{sec:conclusion}.

\section{The Standard Model on a Circle}
\label{sec:landscape}

\subsection{Radion Potential}

Following \cite{Arkani-Hamed:2007ryu}, we consider general relativity coupled to the SM and, possibly, to light axions, and compactify it on a circle with the metric ansatz
\begin{align}
    ds_4^2 = \frac{r^2}{R^2}\, d\tilde{s}_3^2 + R^2 \left(d\varphi - A_i\, dx^i\right)^2 \;,
    \label{eq:metric}
\end{align}
where $\varphi\sim\varphi+2\pi$ (so that $y\equiv R\varphi$ is the coordinate along $S^1$), $A_i$ is the graviphoton, and $r$ is an arbitrary reference scale introduced for convenience, which does not affect the location or the sign of the extrema of $V(R)$. Quantities with tildes are three-dimensional, and $M_{\rm Pl}$ is the reduced Planck mass. The three-dimensional action is then
\begin{align}
     S=\int d^3 x\sqrt{-\tilde{g}}\,\left[\pi r M_{\rm Pl}^2\,\tilde{\mathcal{R}}
     -2\pi rM_{\rm Pl}^2\, (\partial^i \ln{R})(\partial_i \ln{R}) - V(R)\right] \;,
\end{align}
with the radion potential \cite{Arkani-Hamed:2007ryu}
\begin{equation}
    \label{eq:Radion_potential}
    V(R)=V_\mathrm{c.c.}(R) + V_\mathrm{Casimir}(R) \;.
\end{equation}

The contribution of the four-dimensional cosmological constant is
\begin{equation}
    \label{eq:c.c.}
    V_\mathrm{c.c.}(R)= \frac{2\pi r^3}{R^2} \Lambda_\mathrm{c.c.} \;, \qquad
    \Lambda_\mathrm{c.c.} \simeq \SI{2.5e-47}{GeV^4} \;\; \text{\cite{Planck:2018vyg}} \;,
\end{equation}
which is positive and dominates at large $R$.
The Casimir potential receives contributions from all the particles in the spectrum:
\begin{align}
    &V_\mathrm{Casimir}(R)=\sum_{i}(-1)^{s_i}n_i\rho_i(R) \;,
        \label{eq:Casimir_potential}\\
    &\rho_i(R)= \frac{r^3 m_i^2}{4\pi^3 R^4}
    \sum^\infty_{n=1}\frac{K_2(2\pi Rm_in)}{n^2} \cos (n\theta_i) \;,
        \label{eq:Casimir_potential_rho}
\end{align}
where for the $i$-th particle $n_i$ is the number of degrees of freedom, $m_i$ its mass, $s_i=0$ ($s_i=1$) for fermions (bosons), and $\theta_i$ the twist of the boundary condition discussed below; $K_2$ is the modified Bessel function of the second kind.
For massless particles with periodic boundary conditions, \eqref{eq:Casimir_potential_rho} reduces to
\begin{equation}
    \rho_i(R) \xrightarrow{m_i\to0} \frac{r^3}{720 \pi R^6} \;.
\end{equation}
Thus massless bosons (fermions) with periodic boundary conditions give negative (positive) contributions to $V(R)$ at small $R$. For a twisted field the massless contribution is multiplied by
\begin{align}
    \label{eq:twist_factor}
    F(\theta) \equiv \frac{90}{\pi^4}\sum_{n=1}^\infty \frac{\cos(n\theta)}{n^4}
    = 1 - \frac{15}{2}\left(\frac{\theta}{\pi}\right)^2 + \frac{15}{2}\left(\frac{\theta}{\pi}\right)^3 - \frac{15}{8}\left(\frac{\theta}{\pi}\right)^4 \;,
    \qquad 0\le\theta\le 2\pi \;,
\end{align}
which decreases monotonically from $F(0)=1$ to $F(\pi)=-7/8$; in particular, anti-periodic fermions contribute with the same sign as bosons.
For massive particles the contribution is exponentially suppressed as $e^{-2\pi m_i R}$ for $R\gg 1/m_i$. Around the scale set by $\Lambda_{\rm c.c.}$ and the neutrino masses, $1/R\sim 10$--$100\,\textrm{meV}$, only the following particles are relevant: the graviton and the photon (two bosonic degrees of freedom each), the neutrinos (six or twelve fermionic degrees of freedom for Majorana or Dirac neutrinos, respectively), and any additional particles much lighter than the meV scale, such as the axions discussed below.\footnote{The Wilson line of the photon along $S^1$ is an additional modulus \cite{Arkani-Hamed:2007ryu}; we set it to zero. Its potential is generated by charged particles; since the light particles at the meV scale are electrically neutral, it is suppressed by $e^{-2\pi m_e R}$ there and does not affect the analysis. At the heavier thresholds, however, it plays an important role (\cref{sec:thresholds}).} Heavier particles become relevant at smaller $R$ and are discussed in \cref{sec:thresholds}.

\begin{figure}[tbp]
    \centering
    \includegraphics[width=\linewidth]{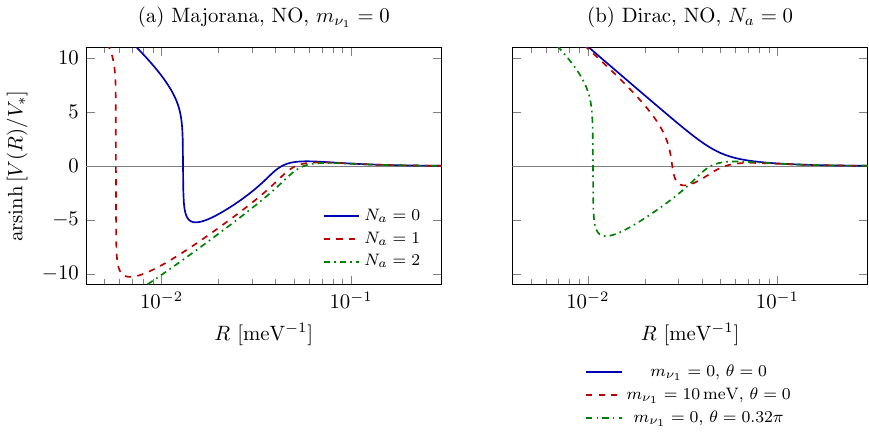}
    \caption{Examples of the radion potential $V(R)$ for NO neutrinos, plotted as $\mathrm{arsinh}[V(R)/V_*]$ with $V_*=V_{\rm c.c.}(R=0.05\,\textrm{meV}^{-1})$ in order to show the sign and the minima over a wide range of scales.
    (a) Majorana neutrinos with $m_{\nu_1}=0$: AdS$_3$ vacua exist for $N_a=0,1$, while for $N_a=2$ the potential has no minimum.
    (b) Dirac neutrinos without axions: for $m_{\nu_1}=0$ and $\theta=0$ there is no vacuum, while an AdS$_3$ vacuum appears for a heavier neutrino ($m_{\nu_1}=\SI{10}{meV}$) or for a non-trivial twist ($\theta=0.32\pi$).}
    \label{fig:radion_potential}
\end{figure}

The qualitative structure of $V(R)$ is then as follows. At large $R$ the positive cosmological constant term dominates; at intermediate $R\sim m_\nu^{-1}$ the massless bosons dominate and give a negative contribution; at small $R\ll m_\nu^{-1}$ the neutrinos behave as massless and the sign of $V(R)$ is controlled by the difference between the bosonic and fermionic degrees of freedom. When fermionic degrees of freedom outnumber bosonic ones, $V(R)\to+\infty$ as $R\to 0$ and the potential can have a minimum, which is AdS$_3$, Minkowski$_3$ or dS$_3$ depending on the neutrino masses. Whether the minimum is AdS therefore depends sensitively on the neutrino masses, reflecting the coincidence $\Lambda_{\rm c.c.}^{1/4}\sim m_\nu$. Examples are shown in \cref{fig:radion_potential}.

\label{sec:counting}%
The behavior at small $R$ can be summarized by counting the light degrees of freedom. Let $N_f$ be the number of fermionic degrees of freedom lighter than $1/R$, and $N_b=4+N_a$ the number of bosonic ones, where $4$ counts the photon and the graviton (two each) and $N_a$ the light axions. For periodic boundary conditions and $R$ much smaller than the inverse masses of these particles, $V(R)\simeq(N_f-N_b)\,\rho_0(R)$ with $\rho_0(R)=r^3/(720\pi R^6)$. At the neutrino scale $N_f=2N_\nu=6$ for Majorana and $N_f=4N_\nu=12$ for Dirac neutrinos ($N_\nu=3$), which defines the critical number of axions
\begin{align}
    \label{eq:Nac}
    N_a^{\rm c}\equiv N_f-4 =
    \begin{cases}
        2 & (\textrm{Majorana}) \;,\\
        8 & (\textrm{Dirac}) \;.
    \end{cases}
\end{align}
For $N_a>N_a^{\rm c}$ the potential is negative and decreases towards smaller $R$, and no minimum forms at this scale. For $N_a=N_a^{\rm c}$ the leading terms cancel, and the sign is determined by the mass corrections, which reduce the fermionic contribution and again make $V(R)$ negative (\cref{sec:with_axions}). For $N_a<N_a^{\rm c}$, $V(R)\to+\infty$ as $R\to0$ and the potential may have a minimum, whose sign depends on the neutrino masses; we find numerically that $N_a\ge N_a^{\rm c}$ is sufficient for the absence of AdS$_3$ vacua at the neutrino scale, while $N_a<N_a^{\rm c}$ does not by itself imply one. At heavier thresholds each charged lepton adds $\Delta N_f=4$ and the pions add $\Delta N_b=3$ (\cref{sec:thresholds}), and for twisted boundary conditions the contribution of each field is weighted by $F(\theta_i)$ (\cref{sec:twist}). Since $F(\theta)\le1$, the periodic compactification maximizes the fermionic contribution, and it is available whenever $U(1)_{B-L}$ is not an unbroken gauge symmetry (cases (i) and (ii) of \cref{sec:twist}); this simple counting therefore gives the critical numbers $2$ and $8$ for all allowed twists. The exclusion of Dirac neutrinos for $3\le N_a\le7$, in contrast, is obtained numerically (\cref{sec:with_axions}).

\subsection{Twisted Boundary Conditions}
\label{sec:twist}

When the theory has a global symmetry, the boundary condition along $S^1$ can be twisted by a symmetry transformation:
\begin{equation}
    \Phi_i(x,y+2\pi R) = e^{i\theta_i} \Phi_i(x,y) \;,
\end{equation}
where $x$ and $y$ are the coordinates of $\mathbb{R}^{1,2}$ and $S^1$, respectively.
The graviton is a real field invariant under all internal symmetries and must be periodic. For the photon, a non-trivial twist would require charge conjugation $A_\mu\to -A_\mu$ to be a symmetry. The twist must be a symmetry of the full theory, and C is broken at $O(1)$ by the weak interactions, whereas $B-L$ is violated at most by Planck-suppressed effects; the photon is therefore periodic as well ($\theta_i=0$).\footnote{If a C-twisted photon were allowed, its contribution would change sign, from $-2\rho_0$ to $-2F(\pi)\rho_0=+\tfrac74\rho_0$, reducing the effective number of bosonic degrees of freedom by $3.75$, and the critical numbers of axions in \cref{eq:Nac} would become $6$ (Majorana) and $12$ (Dirac).}
The SM, however, has the global $U(1)_{B-L}$ symmetry, which is free of all anomalies, including the mixed gravitational anomaly, once right-handed neutrinos are included. Dirac neutrinos are charged under $U(1)_{B-L}$, and, if $U(1)_{B-L}$ is treated as an exact symmetry of the EFT we analyze, we can choose an arbitrary twist $\theta\in[0,2\pi)$ \cite{Harada:2022ijm} (case (i) below). Since lepton mixing breaks the individual lepton flavor numbers, only the common $U(1)_{B-L}$ rotation is a symmetry, and the twist is common to all three generations.

\paragraph{Global versus gauged $U(1)_{B-L}$.}
Since exact global symmetries are not expected to exist in quantum gravity \cite{Banks:1988yz,Banks:2010zn,Harlow:2018tng}, the meaning of the twist depends on how $U(1)_{B-L}$ is realized. We distinguish three cases.
\begin{itemize}
\item[(i)] \emph{Approximate global $U(1)_{B-L}$.} The twist $\theta\in[0,2\pi)$ is a continuous parameter specifying the boundary condition. Each value of $\theta$ defines a separate compactification, and we assume that the AdS conjecture applies to each of them. Our results for this case are obtained by treating $U(1)_{B-L}$ as an exact symmetry of the EFT we analyze, assuming that its breaking by quantum gravity effects is negligible at the scales considered. In particular, Majorana masses induced by Planck-suppressed operators, such as $v^2/M_{\rm Pl}\sim\SI{0.03}{meV}$ from the Weinberg operator, must be small compared with $1/R$ and with the heavier Dirac masses. This is the case studied in Ref.~\cite{Harada:2022ijm}.
\item[(ii)] \emph{Discrete gauge symmetry $\mathbb{Z}_N\subset U(1)_{B-L}$}, obtained for instance when a gauged $U(1)_{B-L}$ is Higgsed by a field of charge $N$ \cite{Krauss:1988zc,Harada:2022ijm}. The holonomy around $S^1$ is then a flat $\mathbb{Z}_N$ connection, $\theta\in2\pi\mathbb{Z}/N$. The different holonomies are discrete sectors rather than moduli, and the analysis at fixed $\theta$ applies to each of them.
\item[(iii)] \emph{Unbroken gauged $U(1)_{B-L}$} with coupling $g_{B-L}$. This requires Dirac neutrinos. The holonomy $\theta$ is then a dynamical Wilson line, and the analysis at fixed $\theta$ does not apply: a vacuum requires $\partial_\theta V=0$ together with stability along $\theta$, and the massless $B-L$ gauge boson contributes two additional bosonic degrees of freedom. We discuss this case separately in \cref{sec:gaugedBL}.
\end{itemize}
Our main conclusion uses only the periodic compactification $\theta=0$, which is available in cases (i) and (ii) (\cref{sec:with_axions}). The continuous twist exists only in case (i), and we use it only to exclude Dirac neutrinos with $N_a\le 2$ for NO and $N_a=0$ for IO (for which the periodic compactification allows light neutrinos); together with the periodic result for $3\le N_a\le7$, this gives the requirement $N_a\ge8$. Dirac neutrinos in case (iii) are not constrained by our analysis (\cref{sec:gaugedBL}), but requires an unbroken $B-L$ gauge force, which tests of the equivalence principle constrain to $g_{B-L}\lesssim10^{-24}$ \cite{Fayet:2017pdp,MICROSCOPE:2022doy}.
In the rest of this paper ``$U(1)_{B-L}$ twist'' refers to case (i) and ``$\mathbb{Z}_N$'' to case (ii).

The Majorana mass term, by contrast, breaks $U(1)_{B-L}$ to the $\mathbb{Z}_2$ subgroup generated by $e^{i\pi(B-L)}$, which acts on the neutrinos as $-1$. Majorana neutrinos therefore only allow for $\theta=0$ or $\pi$, corresponding to the choice of spin structure on $S^1$ or to a twist by this $\mathbb{Z}_2$; at the neutrino scale both realizations of $\theta=\pi$ give the same Casimir energy. Light axions are taken to be periodic.\footnote{One could also impose $\phi(x,y+2\pi R)=\phi(x,y)+2\pi f_a k$ ($k\in\mathbb{Z}$), with $f_a$ the axion decay constant (see \cref{sec:axions}), using the discrete shift symmetry of the axion. This corresponds to a winding configuration, $\phi=\phi_0+kf_a\varphi$, which adds a positive gradient energy and, through the metric \cref{eq:metric}, mixes $d\phi_0$ with the graviphoton; with the coupling $\phi F\tilde F$ it can also induce a Chern--Simons term in three dimensions. For $k\neq0$ the gradient energy adds $\pi k^2f_a^2r^3/R^4$ to $V(R)$, which exceeds the Casimir and cosmological-constant terms by factors of order $(f_aR)^2$ and $f_a^2/(\Lambda_{\rm c.c.}R^2)$; since $f_a$ is far above the QCD scale, $V$ is then positive and decreasing for all radii in the EFT, and these sectors have no vacua. We therefore restrict ourselves to the sector $k=0$ (see \cite{Ibanez:2017kvh,Hamada:2017yji} for discussions of such flux sectors). A twist by $\phi\to-\phi$ is not available: because of the coupling $\phi F\tilde F$, it is a symmetry only in combination with parity, and twisting by an orientation-reversing transformation does not lead to a compactification on $\mathbb{R}^{1,2}\times S^1$. Parity is not a symmetry of the SM in any case. We restrict ourselves to twists by internal symmetries on orientable compactifications.}
These choices are summarized in \cref{tab:casimir_params}.

Through the factor $\cos(n\theta)$ in \eqref{eq:Casimir_potential_rho} and \eqref{eq:twist_factor}, the twist changes the size and the sign of the Casimir energy. As $\theta$ increases from $0$ to $\pi$, the contribution of a fermion changes from fermion-like to boson-like.

\begin{table}[tbp]
    \centering
    \begin{tabular}{|c|c|c|c|c|c|}
        \hline
         & graviton & photon & Dirac neutrino & Majorana neutrino & axion \\ \hline
        $n_i$ & 2 & 2 & 4 & 2 & 1 \\ \hline
        $s_i$ & 1 & 1 & 0 & 0 & 1 \\ \hline
        $\theta_i$ & 0 & 0 & $[0, 2\pi)$ & 0 or $\pi$ & 0 \\ \hline
    \end{tabular}
    \caption{The degrees of freedom $n_i$, the statistics $s_i$, and the allowed boundary conditions $\theta_i$ for the light particles. The neutrino entries are per generation; the total numbers of degrees of freedom are obtained by multiplying by three. The boundary condition for neutrinos is common to all three generations.}
    \label{tab:casimir_params}
\end{table}

\section{AdS Conjecture and the Neutrino Sector}
\label{sec:AdS}

We now apply the non-supersymmetric AdS conjecture. The original conjecture of Ooguri and Vafa \cite{Ooguri:2016pdq} states that non-supersymmetric AdS vacua supported by fluxes are unstable in a consistent theory of quantum gravity. The AdS$_3$ vacua discussed in this paper, however, are not supported by fluxes but by the balance between the cosmological constant and the Casimir energies. In addition, the minima we compute are not expected to be absolutely stable. When the radius shrinks to the scale of the charged particles, suitable Wilson lines make the Casimir energy negative and $V(R)$ decreases towards smaller radii \cite{Hamada:2017yji} (see also \cref{sec:thresholds}), so that the AdS$_3$ minima of the SM have been argued to be metastable; the corresponding decay along the radion has been estimated to be exponentially slow \cite{Mirbabayi:2025kiv}, with the true vacuum expected to lie outside the EFT, possibly at Planckian radii. Since metastable AdS vacua are already consistent with the original conjecture, constraints of this type, including those of \cite{Ibanez:2017kvh,Gonzalo:2018tpb,Harada:2022ijm}, rely on a stronger assumption, which we make explicit:
\begin{quote}
\emph{A perturbatively stable non-supersymmetric AdS minimum of the EFT, whether or not it is metastable in the full theory, is inconsistent with quantum gravity, irrespective of whether it is supported by fluxes.}
\end{quote}
Here the EFT is the SM coupled to gravity, together with the additional light particles we consider, compactified on $S^1$ and restricted to radii above the inverse QCD scale (or to the lower cutoff in \cref{sec:gaugedBL}); a perturbatively stable minimum is a minimum along the radion with all other light fields above the Breitenlohner--Freedman (BF) bound. We apply this assumption to all choices of the boundary conditions allowed by the symmetries of the theory. All our constraints are conditional on it; under the original conjecture alone, the AdS$_3$ minima at the neutrino scale would not constrain the light spectrum (see also \cref{sec:conclusion}).

Throughout this paper we use the best-fit values of the neutrino mass-squared differences from the global analysis NuFIT~6.0 \cite{Esteban:2024eli} (the analysis with IceCube 2024 and Super-Kamiokande atmospheric data):
\begin{align}
    \Delta m_{21}^2 = 7.49 \times \SI{e-5}{eV^2} \;, \qquad
    \Delta m_{3\ell}^2 = \begin{cases}
        \Delta m_{31}^2 = +2.513 \times \SI{e-3}{eV^2} & (\textrm{NO}) \;,\\
        \Delta m_{32}^2 = -2.484 \times \SI{e-3}{eV^2} & (\textrm{IO}) \;,
    \end{cases}
\end{align}
and treat the lightest neutrino mass ($m_{\nu_1}$ for NO and $m_{\nu_3}$ for IO) as a free parameter. The $1\sigma$ uncertainties of these parameters, at the level of $1\%$ for $\Delta m_{3\ell}^2$ and $3\%$ for $\Delta m_{21}^2$, do not affect our conclusions. We use NuFIT~6.0 since it is accompanied by a published analysis \cite{Esteban:2024eli}; with the best-fit values of the more recent release NuFIT~6.1 (IC24 with SK atmospheric data, \url{www.nu-fit.org}), the mass bounds from the periodic compactification quoted below change by at most $\SI{0.02}{meV}$. We assume that the Higgs field and the axions sit at the minima of their potentials, where their potential energies vanish (except for the cosmological constant).

\subsection{Periodic Boundary Conditions without Axions}

We first reproduce the results of \cite{Ibanez:2017kvh}, where neutrinos are periodic and no axions are present.
For Majorana neutrinos, the fermionic degrees of freedom ($6$) exceed the bosonic ones ($4$), but not sufficiently to lift the minimum above zero: we always find an AdS$_3$ vacuum, independently of the neutrino masses. Majorana neutrinos are therefore excluded.
For Dirac neutrinos, with $12$ fermionic degrees of freedom, the result depends on the lightest neutrino mass:
\begin{align}
    \textrm{NO}:\quad
    \begin{cases}
        m_{\nu_1} < \SI{6.50}{meV} & \textrm{no vacuum} \;,\\
        \SI{6.50}{meV} < m_{\nu_1} < \SI{7.63}{meV} & \textrm{dS}_3 \;,\\
        m_{\nu_1} > \SI{7.63}{meV} & \textrm{AdS}_3 \;,
    \end{cases}
    \\
    \textrm{IO}:\quad
    \begin{cases}
        m_{\nu_3} < \SI{2.05}{meV} & \textrm{no vacuum} \;,\\
        \SI{2.05}{meV} < m_{\nu_3} < \SI{2.53}{meV} & \textrm{dS}_3 \;,\\
        m_{\nu_3} > \SI{2.53}{meV} & \textrm{AdS}_3 \;.
    \end{cases}
\end{align}
These bounds are slightly stronger than those in \cite{Ibanez:2017kvh}, $m_{\nu_1}<\SI{7.7}{meV}$ and $m_{\nu_3}<\SI{2.56}{meV}$, largely because of the updated value of the cosmological constant ($\SI{2.6e-47}{GeV^4}$ in \cite{Ibanez:2017kvh}); with their input parameters we reproduce their bounds to within $\SI{0.01}{meV}$. Thus the AdS conjecture leads to an upper bound on the lightest neutrino mass, and Dirac neutrinos are favored \cite{Ibanez:2017kvh}.

\subsection{Twisted Boundary Conditions}
\label{sec:twisted_results}

We next include the $U(1)_{B-L}$ twist of \cref{sec:twist}. For Majorana neutrinos the Majorana mass leaves only the $\mathbb{Z}_2$ subgroup, and the only other possibility is $\theta=\pi$. In this case all the light fields contribute negatively at small $R$, and $V(R)$ has no minimum and runs away to $R\to 0$. This does not change the conclusion of the previous subsection, since the periodic compactification ($\theta=0$) already has an AdS$_3$ vacuum.

\begin{figure}[tbp]
    \centering
    \subfigure[Normal ordering]{\includegraphics[width=0.49\linewidth]{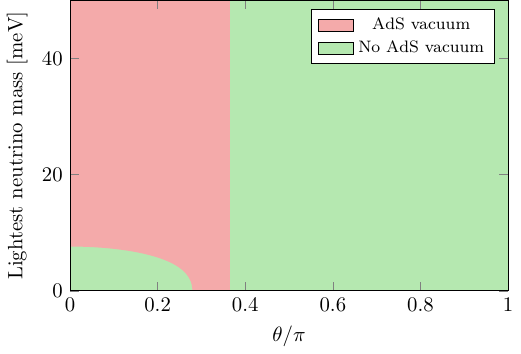}}
    \subfigure[Inverted ordering]{\includegraphics[width=0.49\linewidth]{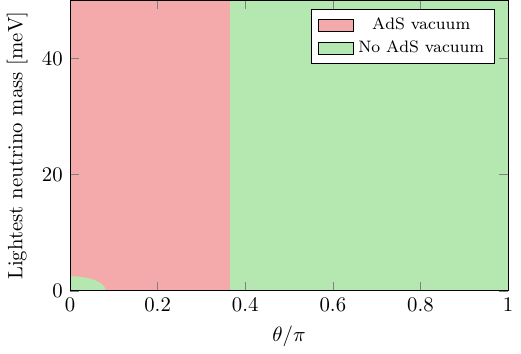}}
    \caption{Vacuum structure for Dirac neutrinos without axions, as a function of the $U(1)_{B-L}$ twist $\theta$ and the lightest neutrino mass ($m_{\nu_1}$ for NO and $m_{\nu_3}$ for IO). ``No AdS vacuum'' means either a dS$_3$ vacuum or no vacuum; the two are not distinguished. The boundary is computed on a grid in $\theta$ and by bisection in the mass, and the right edge is the analytic critical twist $\theta_c$ of \cref{eq:thetac}; we have checked numerically that there is no AdS$_3$ vacuum above $\theta_c$. An AdS$_3$ vacuum exists for any value of the lightest neutrino mass for $0.28\lesssim\theta/\pi\lesssim0.365$ (NO) and $0.085\lesssim\theta/\pi\lesssim0.365$ (IO). The diagrams are symmetric under $\theta\to2\pi-\theta$.}
    \label{fig:ads_na0_n_d}
\end{figure}

Dirac neutrinos behave differently. \Cref{fig:ads_na0_n_d} shows the phase diagrams for Dirac neutrinos without axions, as a function of $\theta$ and the lightest neutrino mass. The left edge $\theta=0$ in \cref{fig:ads_na0_n_d} (a) reproduces the bound $m_{\nu_1}<\SI{7.63}{meV}$ above. As $\theta$ increases, the bound becomes stronger, and for $0.28\lesssim\theta/\pi\lesssim0.365$ an AdS$_3$ vacuum exists for \emph{any} value of the lightest neutrino mass.\footnote{We have scanned the lightest neutrino mass up to $\SI{50}{meV}$, which covers the range allowed by cosmology.} Similarly, for IO an AdS$_3$ vacuum exists for any value of the lightest neutrino mass when $0.085\lesssim\theta/\pi\lesssim0.365$.
Hence, if the full $U(1)_{B-L}$ twist is allowed, Dirac neutrinos are excluded irrespective of their masses \cite{Harada:2022ijm}. 

Harada and Nakayama concluded that $U(1)_{B-L}$ must be broken to a discrete subgroup $\mathbb{Z}_N$, so that only the twists $\theta\in 2\pi\mathbb{Z}/N$ are allowed, with $N$ even since fermion parity is always conserved \cite{Harada:2022ijm}. In their treatment, the dangerous window of $\theta$ is then avoided for $N=2,4,8,10$ (NO) and $N=2,4$ (IO); if only the AdS$_3$ vacua at the neutrino scale are considered, as in this paper, $\mathbb{Z}_{16}$ also avoids it for NO. The $\mathbb{Z}_2$ case, $\theta\in\{0,\pi\}$, however, does not forbid the Majorana mass term, which carries $B-L=\pm2$, and therefore does not protect the Dirac nature of the neutrinos; Ref.~\cite{Harada:2022ijm} thus regards $N=4,8,10$ (NO) and $N=4$ (IO) as the natural possibilities.\footnote{At the neutrino scale the upper edge of the window is fixed analytically by \cref{eq:thetac} to $\theta_c=0.3646\pi$, independently of the neutrino masses and of the oscillation parameters. Ref.~\cite{Harada:2022ijm}, whose twist is normalized in units of $2\pi$, quotes the edge $0.197\times2\pi=0.394\pi$; their analysis includes the charged leptons and mesons, and we find that the difference arises from radion minima at those thresholds for $\theta_c<\theta<0.394\pi$. As discussed in \cref{sec:thresholds}, for $0<\theta<\pi$ such minima exist only on the fixed slice of vanishing electromagnetic Wilson line, and we do not use them. If only the vacua at the neutrino scale are considered, $\mathbb{Z}_{16}$, whose holonomy $3\pi/8$ lies above $\theta_c$, also avoids the window for NO, with the bound $m_{\nu_1}\lesssim\SI{3.96}{meV}$ from $\theta=\pi/4$. Our lower edge of the window ($0.28\pi$ for NO) and our $\mathbb{Z}_N$ mass bounds ($7.63$, $3.96$ and $\SI{5.74}{meV}$ for $\mathbb{Z}_4$, $\mathbb{Z}_8$ and $\mathbb{Z}_{10}$) also differ somewhat from those of \cite{Harada:2022ijm} ($0.262\pi$ and $8.3$, $4.5$, $\SI{6.3}{meV}$); we reproduce their mass bounds with the value $\Lambda_{\rm c.c.}=\SI{3.25e-47}{GeV^4}$ used in \cite{Harada:2022ijm} ($8.33$, $4.58$ and $\SI{6.37}{meV}$), whereas the lower edge of the window is not; we have not identified the origin of this difference.} In this case Dirac neutrinos without axions remain viable for sufficiently light neutrinos (since the window extends to smaller $\theta$ for heavier neutrinos, each non-trivial holonomy below the window gives an upper bound on the lightest neutrino mass \cite{Harada:2022ijm}).

To summarize, without axions Majorana neutrinos are excluded, and Dirac neutrinos are viable only if $U(1)_{B-L}$ is reduced to a suitable $\mathbb{Z}_N$ or is an unbroken gauge symmetry (\cref{sec:gaugedBL}).

\subsection{Including Light Axions}
\label{sec:with_axions}

We now include $N_a$ axions with masses $m_a\ll\textrm{meV}$, which for our purposes are effectively massless and contribute one periodic bosonic degree of freedom each.
The total number of massless bosonic degrees of freedom is $4+N_a$, to be compared with $6$ (Majorana) or $12$ (Dirac) fermionic degrees of freedom.

\paragraph{Majorana neutrinos.}
For $N_a\ge 2$ the bosonic degrees of freedom are equal to or larger than the fermionic ones. For $N_a=2$ the massless contributions cancel exactly, and the neutrino masses, which reduce the fermionic Casimir energy, make $V(R)$ negative at small $R$. For every $N_a\geq2$, no minimum forms for either mass ordering or spin structure, regardless of the lightest neutrino mass. For $N_a\le 1$, by contrast, the periodic compactification has an AdS$_3$ vacuum. Majorana neutrinos are therefore free of AdS$_3$ vacua at the neutrino scale if and only if $N_a\ge 2$. This was already pointed out in \cite{Ibanez:2017kvh}.
The axions need not be much lighter than the neutrinos: for two axions of equal mass $m_a$ we find no AdS$_3$ minimum as long as $m_a\lesssim\SI{51}{meV}$ (NO) or $\SI{71}{meV}$ (IO), i.e.\ roughly up to the heaviest neutrino mass.

\paragraph{Dirac neutrinos.}
We first consider periodic boundary conditions. Additional light bosons deepen the negative region of $V(R)$ at $R\sim m_\nu^{-1}$, and hence make it \emph{easier} to have an AdS$_3$ vacuum. This was already observed for $N_a=1$ in \cite{Ibanez:2017kvh}, including the fact that for IO an AdS$_3$ vacuum then exists even for $m_{\nu_3}=0$. For NO, the upper bound on the lightest neutrino mass becomes $m_{\nu_1}\lesssim\SI{5.28}{meV}$ for $N_a=1$ and $m_{\nu_1}\lesssim\SI{2.83}{meV}$ for $N_a=2$, and for $3\le N_a\le 7$ an AdS$_3$ vacuum exists for any value of $m_{\nu_1}$. For IO, an AdS$_3$ vacuum exists for any value of $m_{\nu_3}$ already for $1\le N_a\le 7$. Thus, even without the twist, three to seven light axions exclude Dirac neutrinos. This follows already from $N_a=3$ (and, for IO, from $N_a=1$): for $N_a<8$, adding a light boson lowers $V(R)$ everywhere while it still tends to $+\infty$ as $R\to0$ and to $0^+$ as $R\to\infty$, so that an AdS$_3$ minimum, once present, persists. For NO with $N_a=1,2$ and a sufficiently light $\nu_1$, Dirac neutrinos survive the periodic compactification. Among the $\mathbb{Z}_N$ of \cite{Harada:2022ijm}, they then survive all holonomies of $\mathbb{Z}_4$, and those of $\mathbb{Z}_{10}$ for $N_a=1$ (with the stronger bound $m_{\nu_1}\lesssim\SI{1.98}{meV}$), whereas for $\mathbb{Z}_8$ and $\mathbb{Z}_{16}$ (which contains $\mathbb{Z}_8$ as a subgroup) with $N_a=1,2$ the holonomy $\theta=\pi/4$, and for $\mathbb{Z}_{10}$ with $N_a=2$ the holonomy $\theta=\pi/5$, give AdS$_3$ vacua for any mass.
For $N_a=2$, $\mathbb{Z}_6$ also becomes viable: its holonomy $\theta=\pi/3$ gives an AdS$_3$ vacuum for $N_a=0,1$, which is why it is not among the $\mathbb{Z}_N$ of \cite{Harada:2022ijm}, but for $N_a=2$ none of its holonomies does, with the bound $m_{\nu_1}\lesssim\SI{2.83}{meV}$ from $\theta=0$. Among even $N\le24$, this is the only $\mathbb{Z}_N$ that becomes newly viable with light axions.
Since the periodic compactification exists for any choice of the surviving subgroup of $U(1)_{B-L}$, this conclusion holds also in the scenario of \cite{Harada:2022ijm}; it does not apply to an unbroken gauged $U(1)_{B-L}$, for which $\theta=0$ is a maximum of the dynamical Wilson line (\cref{sec:gaugedBL}).

Including the twist strengthens the constraint further. At small $R$ the potential is dominated by the massless contributions, proportional to $12F(\theta)-(4+N_a)$, and the AdS$_3$ vacuum appears just below the critical value $\theta_c$ defined by
\begin{align}
    12 F(\theta_c) = 4+N_a \;,
    \label{eq:thetac}
\end{align}
which generalizes \cref{eq:Nac} to the twisted case, with the twelve fermionic degrees of freedom weighted by $F(\theta)$.
The values of $\theta_c$ and the windows of $\theta$ in which an AdS$_3$ vacuum exists for any lightest neutrino mass are listed in \cref{tab:thetac}; for $N_a=0$ they agree with \cref{fig:ads_na0_n_d}. For $3\le N_a\le7$ the window extends down to $\theta=0$, in accordance with the periodic result above. Since $F(0)=1$, such $\theta_c$ exists as long as $N_a<8$, i.e.\ as long as the fermionic degrees of freedom exceed the bosonic ones. For $\theta$ slightly below $\theta_c$, the potential at small $R$ behaves as $V\simeq \epsilon\,\rho_0(R)-c\,r^3m^2/R^4$ with small $\epsilon>0$ and $c>0$, where $\rho_0$ is as in \cref{sec:counting} and the second term, with $m$ a characteristic neutrino mass, comes from the neutrino masses. Here $c>0$ because the mass correction reduces the twisted fermionic contribution, since $\sum_n\cos(n\theta)/n^2>0$ for $\theta<0.42\pi$, which includes all $\theta_c$. The potential therefore has a minimum at $R^2\propto\epsilon/m^2$ with $V<0$, and Dirac neutrinos lead to AdS$_3$ vacua for some $\theta$ whenever $N_a<8$.

\begin{table}[tbp]
    \centering
    \begin{tabular}{c|c|c|c}
        $N_a$ & $\theta_c/\pi$ & window (NO) & window (IO) \\ \hline
        0 & 0.365 & $[0.28,\,\theta_c/\pi]$ & $[0.085,\,\theta_c/\pi]$ \\
        1 & 0.335 & $[0.215,\,\theta_c/\pi]$ & $[0,\,\theta_c/\pi]$ \\
        2 & 0.305 & $[0.125,\,\theta_c/\pi]$ & $[0,\,\theta_c/\pi]$ \\
        3 & 0.273 & $[0,\,\theta_c/\pi]$ & $[0,\,\theta_c/\pi]$ \\
        4 & 0.239 & $[0,\,\theta_c/\pi]$ & $[0,\,\theta_c/\pi]$ \\
        5 & 0.203 & $[0,\,\theta_c/\pi]$ & $[0,\,\theta_c/\pi]$ \\
        6 & 0.162 & $[0,\,\theta_c/\pi]$ & $[0,\,\theta_c/\pi]$ \\
        7 & 0.112 & $[0,\,\theta_c/\pi]$ & $[0,\,\theta_c/\pi]$ \\
    \end{tabular}
    \caption{Critical twist $\theta_c$ of \cref{eq:thetac} and the range of $\theta/\pi$ (with upper end $\theta_c/\pi$) in which Dirac neutrinos with $N_a$ light axions have an AdS$_3$ vacuum for all sampled lightest neutrino masses up to $\SI{50}{meV}$ (lower edges determined to $\pm0.005$; symmetric under $\theta\to2\pi-\theta$). For $N_a\ge8$ there is no such range.}
    \label{tab:thetac}
\end{table}

These results are summarized in \cref{tab:summary}: for $3\le N_a\le7$ only Majorana neutrinos are consistent with the AdS conjecture at the neutrino scale in cases (i) and (ii), whereas for $N_a\ge8$ both are.

\subsection{Heavier Thresholds}
\label{sec:thresholds}

So far we have concentrated on $1/R\sim 10$--$100\,\textrm{meV}$. When the light bosons outnumber the fermions at this scale, $V(R)$ becomes negative and decreases towards smaller $R$. As $R$ decreases further, heavier particles start to contribute to the Casimir energy at $R\sim 1/m$, and new AdS$_3$ minima can appear there \cite{Arkani-Hamed:2007ryu,Ibanez:2017kvh,Gonzalo:2018tpb}. Below the QCD scale, the relevant thresholds are the electron (four fermionic degrees of freedom), the muon (four fermionic degrees of freedom) and the pions (three bosonic degrees of freedom). For Dirac neutrinos the charged leptons carry $B-L=-1$, and the twist is applied to them as well.

We have repeated the analysis of the radion potential including these thresholds, treating the axions as massless (i.e.\ much lighter than the corresponding threshold), scanning the twist $\theta$ for Dirac neutrinos, and setting the electromagnetic Wilson line (holonomy) $\theta_{\rm EM}$ to zero. The numbers of axions needed to remove the radion minima at $\theta_{\rm EM}=0$ are listed in \cref{tab:thresholds}; the results are the same for NO and IO. In terms of the counting of \cref{sec:counting} (given in \cite{Ibanez:2017kvh} for periodic boundary conditions), each charged lepton adds $\Delta N_f=4$: just above the electron (muon) threshold there are $N_f=10$ ($14$) fermionic degrees of freedom for Majorana neutrinos, so that $N_a\ge N_f-4=6$ ($10$) is needed; for Dirac neutrinos $N_f=16$ ($20$) and the corresponding numbers are $12$ and $16$. Since the pions are only slightly heavier than the muon, their bosonic contributions ($\Delta N_b=3$) reduce these numbers to $8$ and $14$, respectively.\footnote{Naive counting, $N_a\ge N_f-7$, would give $7$ and $13$. For these values the $R^{-6}$ terms cancel above the pion threshold, and the remaining $R^{-4}$ terms from the masses are dominated by the positive contribution of the pions, since $2m_{\pi^\pm}^2+m_{\pi^0}^2>4(m_e^2+m_\mu^2)$; this lifts the potential at small $R$ and produces a radion minimum at $1/R\simeq\SI{326}{MeV}$. At this radius $2\pi m_\pi R\simeq2.7$, so this expansion is only heuristic; the numerical result uses the full Casimir energies. Kaons, the $\eta$ meson and heavier hadrons such as $\rho$ and $\omega$, whose contributions are suppressed by $e^{-2\pi m_KR}\sim e^{-9.5}$ or more there, are neglected; including them adds bosonic degrees of freedom and would only lower the numbers in \cref{tab:thresholds}.} For Dirac neutrinos the most dangerous choice at these thresholds is $\theta=0$, and the same numbers are obtained with periodic boundary conditions only.

These radion minima, however, need not be vacua of the full potential. At $\theta_{\rm EM}=0$ periodic charged fermions make the Casimir energy maximal along the Wilson line \cite{Arkani-Hamed:2007ryu,Hamada:2017yji}, and below the QCD scale the charged fermions (electrons and muons, eight degrees of freedom) outnumber the charged bosons ($\pi^\pm$, two degrees of freedom). With the canonically normalized Wilson line and the AdS$_3$ radius $L_{\rm AdS}$ defined by $L_{\rm AdS}^2=2\pi rM_{\rm Pl}^2/|V|$, the ratio of its mass squared to the AdS$_3$ curvature at the radion minimum is
\begin{align}
    m_{\rm WL}^2 L_{\rm AdS}^2 = 4\pi^2 e^2 R^2 M_{\rm Pl}^2\, \frac{\partial_{\theta_{\rm EM}}^2 V}{|V|}\bigg|_{\theta_{\rm EM}=0} \;,
\end{align}
which must satisfy the BF bound $m_{\rm WL}^2 L_{\rm AdS}^2\ge-1$. As noted in \cite{Hamada:2017yji}, the Wilson-line tachyons at the charged-particle thresholds violate this bound by a factor of order $(M_{\rm Pl}R)^2$, so that the AdS curvature is irrelevant and the tachyon signals a genuine instability, as in flat space. For periodic boundary conditions we have computed this ratio at every radion minimum below the QCD scale for all $N_a$ below the values of \cref{tab:thresholds} ($2\le N_a\le7$ for Majorana and $8\le N_a\le13$ for Dirac neutrinos), for both orderings and lightest neutrino masses $0$, $5$ and $\SI{20}{meV}$. The minima lie at $1/R\simeq\SI{0.1}{MeV}$--$\SI{326}{MeV}$, and all of them violate the BF bound by many orders of magnitude, $m_{\rm WL}^2 L_{\rm AdS}^2\lesssim-1.6\times10^{40}$ (e.g.\ $-4\times10^{43}$ for Majorana neutrinos with $N_a=5$ at $1/R\simeq\SI{2.42}{MeV}$).

For Dirac neutrinos with a twist $0<\theta<\pi$ (or, equivalently, $\pi<\theta<2\pi$), the charged leptons have the total twist $\theta+\theta_{\rm EM}$ (up to sign), so that $\partial_{\theta_{\rm EM}} V\ne0$ at $\theta_{\rm EM}=0$ and the radion minima found there are not stationary points of $V(R,\theta_{\rm EM})$; for these, our results apply only to the fixed slice $\theta_{\rm EM}=0$. At $\theta=0$ and $\pi$, by contrast, $\partial_{\theta_{\rm EM}} V=0$ at $\theta_{\rm EM}=0$ by the symmetry $\theta_{\rm EM}\to-\theta_{\rm EM}$. The numbers in \cref{tab:thresholds} should therefore be read as the conditions for the absence of radion minima at $\theta_{\rm EM}=0$, and not as lower bounds on $N_a$ implied by the AdS conjecture: for periodic boundary conditions, the radion minima found for smaller $N_a$ are not vacua. Deriving such bounds would require the stationary points and the mass matrix of $V(R,\theta_{\rm EM})$ (and, for Dirac neutrinos, of its dependence on $\theta$), which we leave for future work. At the neutrino scale, by contrast, the Wilson line potential is suppressed by $e^{-2\pi m_e R}$, and the minima found in the previous subsections are not affected.

Above the QCD scale the analysis involves strongly coupled dynamics, and at even higher scales the SM is fermion dominated (about $90$ fermionic versus $30$ bosonic degrees of freedom above the electroweak scale), so that $V(R)\to+\infty$ as $R\to0$ unless additional bosons are present. Whenever $V(R)<0$ at radii shorter than $1/m_\nu$ (e.g.\ for Majorana neutrinos with $N_a\ge2$), a radion minimum with $V<0$ at $\theta_{\rm EM}=0$ therefore exists at some shorter distance if the SM is extrapolated to short distances, unless $N_a\gtrsim60$ (Majorana) or $66$ (Dirac). We do not apply the conjecture to these minima: below the QCD scale they are unstable along the electromagnetic Wilson line, as shown above, and above it their fate depends on the other Wilson lines and on the UV completion, which contains many additional bosons in string theory (Kaluza--Klein modes, moduli, superpartners). We treat Majorana and Dirac neutrinos in the same way here.

\begin{table}[tbp]
    \centering
    \small
    \begin{tabular}{c|c|c|c|c}
        thresholds & $N_f$ (Maj.\ / Dirac) & $N_b-N_a$ & Majorana & Dirac (any $\theta$) \\ \hline
        neutrinos only & $6$ / $12$ & $4$ & $N_a\ge 2$ & $N_a\ge 8$ \\
        $+\,e$ & $10$ / $16$ & $4$ & $N_a\ge 6$ & $N_a\ge 12$ \\
        $+\,e,\mu$ & $14$ / $20$ & $4$ & $N_a\ge 10$ & $N_a\ge 16$ \\
        $+\,e,\mu,\pi$ & $14$ / $20$ & $7$ & $N_a\ge 8$ & $N_a\ge 14$ \\
    \end{tabular}
    \caption{Number of light axions needed to remove the AdS$_3$ radion minima at vanishing electromagnetic Wilson line, $\theta_{\rm EM}=0$, when the thresholds below the QCD scale are included (the results are identical for NO and IO). The columns $N_f$ and $N_b-N_a$ give the numbers of light fermionic and non-axion bosonic degrees of freedom; the naive counting $N_a\ge N_f-(N_b-N_a)$ of \cref{sec:counting} reproduces all entries except the last row, where the mass corrections shift the result by one (see text). The entries other than the first row are not lower bounds implied by the AdS conjecture (see text). For Dirac neutrinos the twist is applied to both neutrinos and charged leptons; the most dangerous choice is $\theta=0$. The scan covers lightest neutrino masses $0,1,2,5,10,20,30\,$meV, $N_a\le20$, $\theta\in[0,\pi]$ in steps of $0.01\pi$ for $\theta\le0.25\pi$ and $0.05\pi$ above (symmetric under $\theta\to2\pi-\theta$), and $1\sigma$ variations of the oscillation parameters. The row ``$+\,e,\mu$'' is shown only for illustration, since the pions are only slightly heavier than the muon.}
    \label{tab:thresholds}
\end{table}

\subsection{Unbroken Gauged \texorpdfstring{$U(1)_{B-L}$}{U(1)B-L}}
\label{sec:gaugedBL}

We finally consider case (iii) of \cref{sec:twist}, an unbroken gauged $U(1)_{B-L}$ with coupling $g_{B-L}$, which requires Dirac neutrinos. With the equivalence-principle bound $g_{B-L}\lesssim10^{-24}$ (\cref{sec:twist}), the magnetic weak gravity conjecture \cite{Arkani-Hamed:2006emk} then implies a cutoff $\Lambda\lesssim g_{B-L}M_{\rm Pl}\lesssim$ a few keV (realized by a tower of charged states in its tower and sublattice forms). The analysis of this case is therefore meaningful at the neutrino scale, but not at the charged-lepton thresholds; such a low cutoff is itself a strong constraint on this scenario.

The holonomy $\theta$ is now a dynamical Wilson line, and the massless $B-L$ gauge boson contributes two bosonic degrees of freedom. At the neutrino scale the only $B-L$ charged light particles are the neutrinos, whose Casimir energy decreases monotonically from $\theta=0$ to $\theta=\pi$. Hence $\theta=0$ is a maximum along the Wilson line. In analogy with \cref{sec:thresholds}, its canonically normalized mass at an AdS$_3$ radion minimum satisfies $m_{\rm WL}^2L_{\rm AdS}^2=4\pi^2g_{B-L}^2R^2M_{\rm Pl}^2\,\partial_\theta^2V/|V|$. For example, for NO with $N_a=3$ light axions and $m_{\nu_1}=0$, including the two degrees of freedom of the $B-L$ gauge boson, the $\theta=0$ minimum at $1/R\simeq\SI{99}{meV}$ violates the BF bound for $g_{B-L}\gtrsim 1.2\times10^{-30}$. More generally, the BF bound is violated for $g_{B-L}M_{\rm Pl}R\gtrsim(2\pi)^{-1}(|V|/|\partial_\theta^2V|)^{1/2}$, and since $|\partial_\theta^2V|/|V|=O(10)$ at the minima we have checked, any coupling large enough for the cutoff $g_{B-L}M_{\rm Pl}$ to lie above $1/R$ also violates the bound. For smaller $g_{B-L}$ the cutoff $g_{B-L}M_{\rm Pl}\lesssim\SI{3}{meV}$ lies below $1/R$, so that this minimum is outside the regime of validity of the EFT. The Wilson line is therefore driven towards $\theta=\pi$, where the neutrinos are anti-periodic and contribute with the same sign as bosons. We have checked numerically that $\theta=\pi$ is the minimum along the $B-L$ Wilson line for all $R$ and that $V(R,\pi)$ has no minimum in $R$ for both orderings, lightest neutrino masses up to $\SI{30}{meV}$, and $0\le N_a\le 20$; this remains true when the charged leptons and pions are included (at vanishing electromagnetic holonomy), although these scales lie above the cutoff for couplings allowed by the equivalence-principle tests. Therefore, for an unbroken gauged $U(1)_{B-L}$ the branch selected by the Wilson-line dynamics has no vacuum, and the AdS conjecture gives no constraint on $N_a$ from it. We have not classified all stationary points of $V$ in the space of $R$ and the two Wilson lines.

\section{Light Axions from String Theory and Cosmology}
\label{sec:axions}

For Majorana neutrinos, the analysis of the previous section requires at least two bosonic degrees of freedom lighter than roughly the heaviest neutrino, and discriminating Majorana from Dirac neutrinos requires three to seven of them much lighter than the meV scale.
Light scalars are hard to obtain in quantum field theory, since their masses receive large quantum corrections. A well-known exception is the axion, a pseudo Nambu--Goldstone boson whose mass is protected by an approximate shift symmetry. In this section we recall that such axions are expected in string theory, and that cosmological observations may support their existence.

\subsection{Axions in String Theory}

Consider a pseudoscalar $\phi$ coupled to a gauge field as
\begin{align}
    \label{eq:aFF}
    \mathcal{L} = \frac{g^2}{32\pi^2}\frac{\phi}{f_a} F^A_{\mu\nu} \tilde{F}^{A\,\mu \nu} \;,
\end{align}
whose shift symmetry is broken only non-perturbatively, generating a potential
\begin{align}
    \label{eq:axion_potential}
    V(\phi)
    = \Lambda_a^4 \left(1-\cos\frac{\phi}{f_a}\right) , \qquad
    m_a = \frac{\Lambda_a^2}{f_a} \;.
\end{align}

Such couplings are generic in string theory. For example, in type IIB string theory a D7-brane wrapping a four-cycle $\mathcal{C}_I$ in the compactification manifold has the Chern--Simons coupling
\begin{align}
    S_{\rm D7} \supset \int_{\rm D7} C_4\wedge \textrm{Tr}(F\wedge F)
    \quad\longrightarrow\quad
    \int_{\mathbb{R}^{1,3}} \phi_I\, \textrm{Tr}(F\wedge F) \;,\qquad
    \phi_I=\int_{\mathcal{C}_I} C_4 \;.
\end{align}
The number of such axions is given by the number $h^{1,1}_+$ of orientifold-even four-cycles of the compactification manifold, and can be $O(100)$ or more for typical Calabi--Yau manifolds (see \cite{Witten:1984dg,Svrcek:2006yi,Demirtas:2018akl}). The scale of the potential is exponentially sensitive to the instanton action, $\Lambda_a^4\sim M_{\rm Pl}^2\Lambda_{\rm SUSY}^2\, e^{-\mathcal{S}}$ with $\Lambda_{\rm SUSY}$ the supersymmetry-breaking scale and $\mathcal{S}$ the instanton action, so the axion masses are expected to spread over many decades (the axiverse \cite{Arvanitaki:2009fg}). Requiring two or more axions below the neutrino mass scale is then not a strong additional assumption. If the number of axions is large and their masses are spread roughly uniformly in the logarithm from $H_0$ to high scales, however, a sizable fraction of them lies below the meV scale, and $N_a\ge8$ is likely; in that case both Majorana and Dirac neutrinos are compatible with the AdS conjecture at the neutrino scale. The discriminating window $3\le N_a\le7$ requires a moderate number of axions below the meV scale, which is realized if the total number of axions is moderate or most of them are heavy. Ultralight axions, however, require a shift symmetry of good quality, which is not automatic in quantum gravity \cite{Kamionkowski:1992mf,Holman:1992us,Barr:1992qq,Kallosh:1995hi,Banks:2010zn,Harlow:2018tng}.

\subsection{Candidates for the Light Axions}
\label{sec:candidates}

Any axion with $m_a\ll\textrm{meV}$ counts in our analysis. Several candidates are motivated independently (\cref{tab:axion_candidates}).

\begin{itemize}
\item \textbf{QCD axion.} The QCD axion solving the strong CP problem \cite{Peccei:1977hh,Peccei:1977ur,Weinberg:1977ma,Wilczek:1977pj} has $m_a\simeq \SI{5.7}{\micro eV}\,(\SI{e12}{GeV}/f_a)$ \cite{GrillidiCortona:2015jxo}, which is much lighter than the meV scale for $f_a\gtrsim\SI{e11}{GeV}$. It can also be the dark matter (DM).
\item \textbf{Fuzzy dark matter.} An ultralight axion can constitute (part of) DM. Its mass is bounded from below by the Lyman-$\alpha$ forest \cite{Irsic:2017yje,Nori:2018pka} and the subhalo mass function \cite{Schutz:2020jox}, $m_a\gtrsim\SI{2e-21}{eV}$, and more strongly by the dynamical heating of ultra-faint dwarf galaxies \cite{Dalal:2022rmp}, $m_a\gtrsim\SI{3e-19}{eV}$; these bounds assume that the axion constitutes all of the DM.
\item \textbf{Quintessence axion.} If dark energy is dynamical, as hinted at by the recent DESI results \cite{DESI:2024mwx,DESI:2025zgx}, it may be an axion with $m_a\lesssim H_0\sim\SI{e-33}{eV}$ \cite{Nomura:2000yk,Ibe:2018ffn}. Such dynamical dark energy is also motivated by the difficulty of constructing dS vacua in string theory \cite{Obied:2018sgi}. A rolling quintessence field, however, is outside the framework of our analysis, which assumes a cosmological constant (\cref{sec:conclusion}), and does not count towards $N_a$.
\item \textbf{Early dark energy.} An axion with potential $V=m^2f_a^2(1-\cos(\phi/f_a))^n$, $n\simeq 3$, and $m\sim\SI{e-27}{eV}$, has been proposed to alleviate the $H_0$ tension \cite{Karwal:2016vyq,Poulin:2018dzj,Poulin:2018cxd}, although it requires fine-tuning of the potential and is in tension with the axionic weak gravity conjecture \cite{Rudelius:2022gyu}.
\item \textbf{$S_8$ tension.} An axion with $\SI{e-28}{eV}\lesssim m_a\lesssim\SI{e-25}{eV}$ suppresses the growth of structure at $8h^{-1}\,$Mpc scales and can reduce the $S_8$ tension from $2.7\sigma$ to $1.6\sigma$ \cite{Rogers:2023ezo}.
\item \textbf{Cosmic birefringence.} The isotropic rotation of the CMB polarization, $\beta=0.34\pm0.09\,$deg \cite{Minami:2020odp,Eskilt:2022cff}, can be explained by an axion coupled to photons \cite{Fujita:2020ecn}; for a cosine potential with $f_a\sim M_{\rm Pl}$, the Chandra bound on the photon coupling requires $m_a\gtrsim\SI{2e-37}{eV}$, and the analysis of \cite{Fujita:2020ecn} covers masses up to $m_a\simeq10^{-25.5}\,\textrm{eV}\simeq\SI{3e-26}{eV}$. The interpretation of $\beta$ is subject to an $n\pi$ ambiguity \cite{Naokawa:2024xhn}.
\end{itemize}

\begin{table}[tbp]
    \centering
    \begin{tabular}{c|c}
        candidate & mass range \\ \hline
        QCD axion & $\simeq \SI{5.7e-6}{eV}\,(\SI{e12}{GeV}/f_a)$ \\
        fuzzy DM & $\gtrsim\SI{2e-21}{eV}$ ($\gtrsim\SI{3e-19}{eV}$) \\
        $S_8$ tension & $\SI{e-28}{eV}$ -- $\SI{e-25}{eV}$ \\
        early dark energy ($H_0$ tension) & $m\sim\SI{e-27}{eV}$$^\dagger$ \\
        cosmic birefringence & $\SI{2e-37}{eV}$ -- $\SI{3e-26}{eV}$ \\
        quintessence$^\ddagger$ & $\lesssim\SI{e-33}{eV}$ \\
    \end{tabular}
    \caption{Some independently motivated candidates for axions lighter than the meV scale. For fuzzy DM, the bound in parentheses is from ultra-faint dwarf galaxies \cite{Dalal:2022rmp}. $^\dagger$The scale $m$ in the potential $m^2f_a^2(1-\cos(\phi/f_a))^n$; for $n=3$ the fluctuation mass at the minimum vanishes, and in any case it is far below the meV scale. $^\ddagger$Outside the framework of our analysis, which assumes a cosmological constant, and not counted in $N_a$. Any two distinct axions among the others suffice to remove the AdS$_3$ vacua at the neutrino scale for Majorana neutrinos; heavier thresholds require more axions (\cref{tab:thresholds}).}
    \label{tab:axion_candidates}
\end{table}

If the present cosmological anomalies are taken at face value, they may point to more than one ultralight axion, although we cannot infer the number of independent fields from this list. The axion masses required to explain these phenomena differ in several cases (\cref{tab:axion_candidates}); for instance, the early dark energy axion cannot be the dark matter. Early dark energy also requires a larger matter density and makes the $S_8$ tension worse \cite{Jedamzik:2020zmd,Hill:2020osr,Ivanov:2020ril,DAmico:2020ods}, and a single axion responsible for both early dark energy and cosmic birefringence would change the shape of the CMB $EB$ power spectrum \cite{Eskilt:2023nxm}. On the other hand, the mass ranges for the $S_8$ tension and cosmic birefringence overlap, so that these two could in principle be explained by a single axion (compare the mass ranges in \cite{Rogers:2023ezo,Fujita:2020ecn}). These hints should therefore be regarded as suggestive rather than as a determination of $N_a$.

Our counting of $N_a$ assumes that the only additional light particles are axions. AdS$_3$ vacua can also be avoided by other light particles. For example, light periodic fermions make the potential fermion dominated below the neutrino scale and can remove the AdS$_3$ vacuum for Majorana neutrinos \cite{Ibanez:2017kvh,Gonzalo:2021fma}; we find that two massless periodic Weyl fermions suffice for both orderings and any lightest neutrino mass. Light fermions are technically natural, and are therefore an alternative to light bosons (for periodic boundary conditions). They make the small-$R$ region even more fermion dominated, so that the potential is positive rather than negative below the neutrino scale, and if they carry a continuous global symmetry they admit twists and face the same problem as Dirac neutrinos. Light scalars other than axions are possible in principle, but their small masses are hard to protect from quantum corrections. Massless or very light vector bosons (dark photons) would also contribute two (massless) or three (massive, with $m\ll1/R$) bosonic degrees of freedom each and could play a similar role \cite{Ibanez:2017kvh}; in this paper we focus on axions, which are generic in string theory compactifications.

\section{Conclusion and Discussion}
\label{sec:conclusion}

We have revisited the constraints that the non-super\-symmetric AdS conjecture places on the neutrino sector when the SM is compactified on a circle. Including the $U(1)_{B-L}$ twisted boundary conditions and the light axions expected from string theory, we find that with three to seven axions much lighter than the meV scale only Majorana neutrinos avoid AdS$_3$ vacua at the neutrino scale, contrary to the earlier claim that the neutrinos should be Dirac \cite{Ooguri:2016pdq,Ibanez:2017kvh,Gonzalo:2018tpb}; with eight or more, both are allowed. The result does not need the continuous $U(1)_{B-L}$ twist, since in this range Dirac neutrinos give AdS$_3$ vacua for any masses already with periodic boundary conditions, which exist whether $U(1)_{B-L}$ is an approximate global symmetry or is reduced to a discrete gauge subgroup. If instead $U(1)_{B-L}$ is an unbroken gauge symmetry, its Wilson line is dynamical, and on the branch it selects we find no three-dimensional vacuum within the regime of validity of the EFT. Returning to the question in the title, it is the Majorana neutrinos that order the axions: through the AdS conjecture they require additional light degrees of freedom, which string compactifications can provide as ultralight axions, some of which may already have left traces in cosmological data. In the rest of this section we comment on the relation to previous work, on the assumptions of our analysis, and on its implications.

\paragraph{Comparison with previous work.}
Compared to \cite{Ibanez:2017kvh,Harada:2022ijm}, our new results are:
\begin{itemize}
\item for periodic Dirac neutrinos with $3\le N_a\le7$, the AdS$_3$ vacuum cannot be avoided by lowering the lightest neutrino mass for NO (for IO this follows from the case $N_a=1$ of \cite{Ibanez:2017kvh});
\item the extension of the fixed-twist analysis of \cite{Harada:2022ijm} to $N_a>0$: the critical twist $\theta_c$ shows that the counting of \cite{Ibanez:2017kvh} governs all twists, and $N_a=8$ already suffices;
\item the $\mathbb{Z}_N$ bounds with light axions;
\item a quantitative BF-bound analysis of the electromagnetic Wilson line at all threshold minima for periodic boundary conditions, extending \cite{Hamada:2017yji}, and of the $B-L$ Wilson line for an unbroken gauged $U(1)_{B-L}$.
\end{itemize}
Without light axions, Dirac neutrinos with a sufficiently small lightest neutrino mass remain compatible with the AdS conjecture if $U(1)_{B-L}$ is reduced to a suitable $\mathbb{Z}_N$ \cite{Harada:2022ijm}, and we find that this extends to $N_a\le2$ for NO. Our conclusion therefore rests on the expectation, from string theory and possibly from cosmology, that three to seven axions are much lighter than the meV scale. See also \cite{Gonzalo:2021zsp} for a related argument based on different conjectures, which we do not analyze here.

\paragraph{Assumptions and UV sensitivity.}
Our constraints rely on the strengthened conjecture of \cref{sec:AdS}, that perturbatively stable AdS minima of the EFT are inconsistent even if metastable. Under the original conjecture no constraint would follow, since decays of the AdS$_3$ minima towards radii outside the EFT have been argued to exist, along the electromagnetic Wilson line \cite{Hamada:2017yji} and along the radion \cite{Mirbabayi:2025kiv}, where the latter rate is estimated to be exponentially slow. Whether the strengthened assumption holds in quantum gravity is an open question. For instance, perturbatively stable non-supersymmetric AdS$_4$ vacua of massive type IIA string theory are known \cite{Guarino:2020flh,Guarino:2020jwv}, and at least one of them has been found to decay non-perturbatively through a dressed bubble of nothing \cite{Bomans:2021ara}; 
such vacua are consistent with the original conjecture, but, being perturbatively stable, they would be counterexamples to a literal form of our assumption if they are genuine vacua of string theory, whether or not they decay non-perturbatively.
Our assumption, which is also implicit in \cite{Ibanez:2017kvh,Harada:2022ijm}, should therefore be regarded as a working hypothesis. Other instabilities of the full theory may also matter, for example the bubble of nothing \cite{Witten:1981gj,GarciaEtxebarria:2020xsr}, which requires the total holonomy around $S^1$ to act as $(-1)^F$ on all fermions. It therefore does not exist for the periodic compactifications on which our conclusions rely, nor for other twists by global symmetries; for holonomies of gauge symmetries, generalized Kaluza--Klein instantons may exist \cite{Ooguri:2017njy}. Finally, we have not used the radion minima at shorter distances, which necessarily appear once the light bosons dominate at the neutrino scale (\cref{sec:thresholds}); our results concern the vacua at the neutrino scale.

\paragraph{Other compactifications.}
We have considered compactifications on $S^1$. Refs.~\cite{Ibanez:2017kvh,Hamada:2017yji} also derived constraints from two-dimensional vacua on $T^2$, where independent twists along the two cycles are possible, and related constraints arise in other setups such as the dark dimension scenario \cite{Anchordoqui:2023wkm}. With more independent twists available, we expect the $T^2$ compactification to strengthen rather than weaken the constraints on Dirac neutrinos. For Majorana neutrinos with $N_a\ge2$ the light bosons dominate on each cycle, and we do not expect new AdS$_2$ vacua at the neutrino scale, although independent spin structures and the AdS$_2$ case deserve a separate analysis, which we leave for future work.

\paragraph{Dynamical dark energy.}
We have assumed that the dark energy is a cosmological constant. If it is instead a quintessence field, the would-be AdS$_3$ vacua acquire a runaway direction and the AdS conjecture does not apply directly; one then needs a different assumption, such as the AdS distance conjecture \cite{Lust:2019zwm} and the dS conjecture applied to AdS vacua as in \cite{Gonzalo:2021zsp}, which we do not pursue in this paper.

\paragraph{Experimental tests.}
With three to seven light axions, and unless $U(1)_{B-L}$ is an unbroken gauge symmetry, our analysis favors Majorana neutrinos, so that neutrinoless double beta decay is allowed. Our analysis gives no lower bound on its rate: it gives no bound on the lightest neutrino mass in the Majorana case, and for NO the effective Majorana mass $m_{\beta\beta}=|\sum_iU_{ei}^2m_i|$ can be suppressed by cancellations due to the Majorana phases \cite{Xing:2015zha}. The current best limit on the effective Majorana mass comes from KamLAND-Zen \cite{KamLAND-Zen:2024eml}, and the inverted ordering will be probed by the next-generation experiments such as LEGEND-1000 \cite{LEGEND:2021bnm} and nEXO \cite{nEXO:2021ujk}. The sum of the neutrino masses is constrained by cosmology: DESI DR2 combined with the CMB gives $\sum m_\nu<\SI{0.064}{eV}$ (95\% C.L., $\Lambda$CDM) \cite{DESI:2025zgx}, which already puts the inverted ordering under pressure, and further progress is expected from Subaru-PFS \cite{PFSTeam:2012fqu} and Euclid \cite{Euclid:2024imf}. The light axions themselves can be searched for in cosmology and in laboratory experiments. An unbroken gauged $U(1)_{B-L}$, the remaining option for Dirac neutrinos with $3\le N_a\le7$, can be probed by tests of the equivalence principle and fifth-force searches \cite{Fayet:2017pdp,MICROSCOPE:2022doy}.

\section*{Acknowledgments}

DK was supported by JSPS KAKENHI Grant Number 24KJ0613.
RO and SS were supported by Forefront Physics and Mathematics Program to Drive Transformation (FoPM), a World-leading Innovative Graduate Study (WINGS) Program, the University of Tokyo, by the JSPS Research Fellowship for Young Scientists, by JSPS KAKENHI Grant Number JP24KJ0838/JP25KJ0857, and by the JSR Fellowship, the University of Tokyo.
YW was supported by the JSPS Overseas Research Fellowships and by the U.S.\ Department of Energy under Award No.\ DE-SC0009937.
MY was supported in part by the World Premier International Research Center Initiative (WPI), MEXT, Japan; JSPS KAKENHI Grant No.~23K25865; JST, Japan (CREST Grant No.~JPMJCR26XA, Moonshot R\&D Grant No.~JPMJMS256E); and IBM-UTokyo-sponsored research.
HM was supported by the NSF grant PHY-2515115, by the U.S. Department of Energy (DE-AC02-05CH11231), by the JSPS Grant-in-Aid for Scientific Research JP23K03382, MEXT Grant-in-Aid for Transformative Research Areas (A) 26H00401, 26A204, 26H00403, Hamamatsu Photonics, K.K., Tokyo Dome Corporation, and by the World Premier International Research Center Initiative (WPI) MEXT, Japan.
In the final stages of this multi-year project, the authors used AI tools (Anthropic Claude Code and OpenAI ChatGPT) to draft and revise the text of this manuscript from the authors' notes, to organize the literature, to write and debug the numerical and plotting scripts, and to check the manuscript against the numerical results.
All text, claims, and references were checked and revised by the authors.

\bibliographystyle{utcaps_mod}
\bibliography{ref}
\end{document}